\documentclass[11pt]{article}
\usepackage[margin=1in]{geometry}
\usepackage{amsmath,amsthm,amssymb,amsfonts,mathtools}
\usepackage{xcolor}
\usepackage{bbm}
\usepackage{hyperref}
\usepackage{enumitem}
\usepackage{authblk}

\hypersetup{colorlinks=true, linkcolor=blue, citecolor=blue, urlcolor=blue}

\newtheorem{theorem}{Theorem}[section]
\newtheorem{definition}[theorem]{Definition}
\newtheorem{lemma}[theorem]{Lemma}
\newtheorem{proposition}[theorem]{Proposition}

\theoremstyle{remark}
\newtheorem{remark}[theorem]{Remark}

\newcommand{\Tr}{\operatorname{Tr}}
\newcommand{\id}{\operatorname{id}}

\newcommand{\SOT}{\mathrm{SOT}}

\newcommand{\T}{\mathcal T}

\newcommand{\N}{\mathbb N}
\newcommand{\C}{\mathbb C}

\title{\textbf{On $C^*$-extreme points and maximal dilations of unital strongly entanglement-breaking maps}}
\author{Bui Ngoc Muoi}
\date{}

\begin{document}
\maketitle

\begin{abstract}
 We characterize $C^*$-extreme points and maximal dilation of the set of unital strongly entanglement-breaking ($\operatorname{USEB}$) maps defined on infinite-dimensional separable Hilbert spaces. We show that these maps admit the form 
 \begin{equation*}
   \Phi(X)=\sum_{k=1}^N\omega_k(X)S_k,\quad N\leq\infty, 
 \end{equation*}
 where $\{w_k\}$  are linear extremal normal states, $\{S_k\}$ are  projection-valued measures with $\sum_{k=1}^N S_k=I.$ 
\end{abstract}


\section{Introductions and Preliminaries}

Throughout the paper, $H_1$ and $H_2$ are complex separable Hilbert spaces.  We write $\T(H)$ for the trace-class operators on $H$ and $B(H)$ for the bounded operators on $H$. A \textit{quantum channel} is a linear completely positive and trace-preserving map. 

\begin{definition}\rm
A quantum channel
$$
   \Gamma:\T(H_2)\to \T(H_1)
$$
is called \emph{entanglement breaking} (EB) if for every auxiliary Hilbert space $H_R$ and every state $\rho\in S(H_R\otimes H_2)$, the output
$$
   (\id_R\otimes \Gamma)(\rho)
$$
is separable in $S(H_R\otimes H_1)$.

It is called \emph{strongly entanglement breaking} (SEB) if the same output is always countably separable, that is, it belongs to the closed convex hull generated by a countable family of product states in the relevant representation.
\end{definition}

\begin{definition}\rm
A normal unital completely positive map
$$
   \Phi:B(H_1)\to B(H_2)
$$
is called \emph{USEB} if it is the dual map of an SEB channel
$$
   \Gamma:\T(H_2)\to \T(H_1).
$$
Equivalently,  $\Phi$ has a representation
\begin{equation}\label{USEB}
   \Phi(X)=\sum_{k\in I}\omega_k(X)E_k,
\end{equation}
where $I$ is finite or countable, each $\omega_k$ is a normal state on $B(H_1)$, each $E_k\in B(H_2)^+$, and
\begin{equation}
   \sum_{k\in I}E_k=I_{H_2}
\end{equation}
in norm if $I$ is finite and in the strong operator topology (SOT) if $I$ is countable.
\end{definition}

\begin{definition}\rm
Let $\mathcal A$ be a set of unital completely positive maps from $B(H_1)$ to $B(H_2)$ which is closed under $C^*$-convex combinations.  A map $\Phi\in\mathcal A$ is called a \textit{$C^*$-extreme point} of $\mathcal A$ if whenever
\begin{equation}\label{eq:cstar-comb}
   \Phi(X)=\sum_{r=1}^m C_r^*\Phi_r(X)C_r,
   \qquad X\in B(H_1),
\end{equation}
where $\Phi_r\in\mathcal A$, the operators $C_r\in B(H_2)$ are invertible, and
$$
   \sum_{r=1}^m C_r^*C_r=I,
$$
then each $\Phi_r$ is unitarily equivalent to $\Phi$, i.e. there is a unitary $U_r\in B(H_2)$ such that
$$
   \Phi_r(X)=U_r^*\Phi(X)U_r,
   \qquad X\in B(H_1).
$$
\end{definition}

\begin{definition}\rm
In the expression \eqref{USEB} of a $\operatorname{USEB}$ map, the family
$$
   E=\{E_k\}_{k\in I},\qquad E_k\ge 0,
   \qquad \sum_kE_k=I,
$$
is a normalized POVM on $I$.  It is called a projection value measure (PVM) if each $E_k$ is a projection and $E_kE_l=0$ for $k\ne l$.
\end{definition}

\section{Finite-dimensional case}

In this section assume
$$
   H_1\cong \C^{d_1},\qquad H_2\cong \C^{d_2}.
$$
Thus $B(H_i)=M_{d_i}(\C)$ and all sums are finite whenever the representation is finite.

\begin{lemma}[Finite coefficient uniqueness]\label{lem:finite-coeff-unique}
Let $\omega_1,\ldots,\omega_N$ be linearly independent linear functionals on $M_{d_1}$.  If
\begin{equation}\label{eq21}
  \sum_{k=1}^N \omega_k(X)A_k
   =
   \sum_{k=1}^N \omega_k(X)B_k,
   \qquad X\in M_{d_1},  
\end{equation}

then $A_k=B_k$ for every $k$.
\end{lemma}

\begin{proof}
Since $\omega_1, \ldots,\omega_N$ are linearly independent, there exist matrices $X_1,\ldots,X_N\in M_{d_1}$ such that
$$
   \omega_j(X_i)=\delta_{ij}.
$$
Indeed, the restriction map
$$
   M_{d_1}\to \C^N,
   \qquad X\mapsto (\omega_1(X),\ldots,\omega_N(X))
$$
has range of dimension $N$ hence it is a surjection. Therefore, for each standard basis vector
$$
e_i=(0,\ldots,0,1,0,\ldots,0)\in\mathbb C^N,
$$
there exists $X_i\in M_{d_1}$ such that
$$
T(X_i)=e_i.
$$
Equivalently,
$$
\omega_j(X_i)=\delta_{ij},
\qquad
1\le i,j\le N.
$$   Evaluating the identity \eqref{eq21} at $X_i$ gives $A_i=B_i$.
\end{proof}

Fix a set of linearly independent normal states
$$
   \Omega=\{\omega_1,\ldots,\omega_N\}
$$
on $M_{d_1}$ and consider the $C^*$-convex set
$$
   \mathcal A_\Omega(M_{d_1},M_{d_2})
   =
   \left\{\Phi_E(X)=\sum_{k=1}^N\omega_k(X)E_k:
   E_k\ge 0,\ \sum_{k=1}^N E_k=I\right\}.
$$
Here the states are fixed, only the POVM $E=\{E_k\}$ varies. For EB maps defined on finite-dimensional systems, we can always choose the set of associated states $\{w_k\}$ in \eqref{USEB} to be linearly independent.

\begin{theorem}\label{thm:finite-fixed}
Let $\Phi_E\in\mathcal A_\Omega(M_{d_1},M_{d_2})$.  Then
$$
   \Phi_E \text{ is } C^*\text{-extreme in }\mathcal A_\Omega
$$
if and only if
$$
   E_k \text{ are mutually orthogonal projections and }
   \sum_{k=1}^N E_k=I.
$$
\end{theorem}

\begin{proof}
The map
$$
   E=\{E_k\}_{k=1}^N
   \longmapsto
   \Phi_E
$$
is a one-to-one correspondence between normalized POVMs on $\{1,\ldots,N\}$ and maps in $\mathcal A_\Omega$.  Injectivity follows from Lemma \ref{lem:finite-coeff-unique}.  It also preserves $C^*$-convex combinations in the sense that
$$
  \sum_{r=1}^m C_r^*\Phi_{E^{(r)}}(X)C_r
  =
  \sum_{k=1}^N \omega_k(X)\left(\sum_{r=1}^m C_r^*E_k^{(r)}C_r\right).
$$
Therefore $\Phi_E$ is $C^*$-extreme in $\mathcal A_\Omega$ exactly when the POVM $E$ is $C^*$-extreme among normalized POVMs on the finite set.
A normalized POVM on a finite set is $C^*$-extreme if and only if it is spectral, i.e. a PVM, see \cite[Theorem 3.11]{BBK21}.  Hence $\Phi_E$ is $C^*$-extreme if and only if all $E_k$ are mutually orthogonal projections summing to $I$.
\end{proof}

\begin{lemma}\label{lem:trace-obstruction}
Let $0\le A\le I$ be a finite-dimensional positive contraction.  If $A$ is not a projection, then for $0<b<a<1$ the operator
$$
   f(A):=aA\bigl(bI+(a-b)A\bigr)^{-1}
$$
is not unitarily equivalent to $A$.
\end{lemma}

\begin{proof}
The scalar function
$$
   f(t)=\frac{at}{b+(a-b)t}
$$
satisfies
$$
   f(t)-t=\frac{(a-b)t(1-t)}{b+(a-b)t}\neq0,
   \qquad 0<t<1.
$$
If $A$ is not a projection, it has at least one eigenvalue in $(0,1)$.  The eigenvalues $0$ and $1$ are fixed by $f$, while every eigenvalue in $(0,1)$ is strictly increased.  Hence
$$
   \Tr f(A)\neq\Tr A.
$$
Unitary equivalence preserves trace, so $f(A)$ cannot be unitarily equivalent to $A$.
\end{proof}

The following is a direct proof of Theorem \ref{thm:finite-fixed} without citing the result in \cite[Theorem 3.11]{BBK21}. These arguments will be extended in the next section to infinite-dimensional quantum systems. 
\begin{proposition}\label{prop:finite-proj-necessity}
Let
$$
   \Phi(X)=\sum_{k=1}^N\omega_k(X)S_k,
   \qquad S_k\ge 0,
   \qquad \sum_{k=1}^N S_k=I,
$$
belong to $\mathcal A_\Omega$, with $\omega_1,\ldots,\omega_N$ linearly independent.  If $\Phi$ is $C^*$-extreme in $\mathcal A_\Omega$, then each $S_k$ is a projection.
\end{proposition}

\begin{proof}
Assume that $S_{k_0}$ is not a projection.  Choose $0<b<a<1$ and define
$$
   d_k^+=\begin{cases}a,&k=k_0,\\ b,&k\ne k_0,\end{cases}
   \qquad
   d_k^-=1-d_k^+.
$$
Set
$$
   \Psi_\pm(X)=\sum_{k=1}^N d_k^\pm\omega_k(X)S_k.
$$
Then $\Psi_++\Psi_-=\Phi$.  Put
$$
   T_+=\Psi_+(I)=bI+(a-b)S_{k_0},
   \qquad
   T_-=(1-b)I+(b-a)S_{k_0}.
$$
Both $T_+$ and $T_-$ are strictly positive and invertible.  Define
$$
   C_\pm=T_\pm^{1/2},
   \qquad
   \Phi_\pm(X)=T_\pm^{-1/2}\Psi_\pm(X)T_\pm^{-1/2}.
$$
Then $\Phi_\pm\in\mathcal A_\Omega$ and
$$
   \Phi=C_+^*\Phi_+C_+ + C_-^*\Phi_-C_-.
$$
If $\Phi$ is $C^*$-extreme, then $\Phi_+$ is unitarily equivalent to $\Phi$.  By finite coefficient uniqueness, the coefficient of $\omega_{k_0}$ in $\Phi_+$ must be unitarily equivalent to $S_{k_0}$.  But this coefficient is
$$
   R_{k_0}^+
   =aT_+^{-1/2}S_{k_0}T_+^{-1/2}
   =aS_{k_0}\bigl(bI+(a-b)S_{k_0}\bigr)^{-1},
$$
which is not unitarily equivalent to $S_{k_0}$ by Lemma \ref{lem:trace-obstruction}.  This contradiction proves that $S_{k_0}$ is a projection.
\end{proof}

\begin{proposition}\label{prop:projection-orthogonal-finite}
Let $S_1,\ldots,S_N$ be projections on $H_2$ such that
$$
   \sum_{k=1}^N S_k=I.
$$
Then $S_jS_k=0$ whenever $j\ne k$.
\end{proposition}

\begin{proof}
Fix $k$ and let $x\in S_kH_2$.  Then $S_kx=x$, and hence
$$
   0=\langle (I-S_k)x,x\rangle
    =\sum_{j\ne k}\langle S_jx,x\rangle.
$$
Every term in the last sum is nonnegative.  Therefore $\langle S_jx,x\rangle=0,
   \qquad j\ne k.$
Since $S_j\ge 0$, this implies $S_j^{1/2}x=0$, hence $S_jx=0$.  Therefore $S_jS_k=0$.
\end{proof}

\section{$C^*$-extreme point of infinite-dimensional USEB maps}

We now consider infinite-dimensional Hilbert spaces $H_1,H_2$. Consider USEB the set of unital strongly entanglement-breaking maps from $B(H_1)$ to $B(H_2)$.

\begin{definition}\label{def:separating}\rm
Let $\Omega=\{\omega_k\}_{k\in\N}$ be normal states on $B(H_1)$.  We say that $\Omega$ is \emph{coefficient separating} if for every $k\in\N$ there exists $X_k\in B(H_1)$ such that
\begin{equation}\label{coe-sepa}
     \omega_j(X_k)=\delta_{jk},
   \qquad j,k\in\N.
\end{equation}
\end{definition}

Let
$$
   \mathcal A_\Omega(B(H_1),B(H_2))
   =
   \left\{
   \Phi_E(X)=\sum_{k=1}^\infty \omega_k(X)E_k:
   E_k\ge 0,
   \sum_{k=1}^\infty E_k=I\text{ in }\SOT
   \right\}.
$$
The series is understood in the strong operator topology with $X=I$ and in the WOT for general $X\in B(H_1)$. Since $\Omega$ is coefficient separating, applying the map $\Phi_E$ to $X_k$ in \eqref{coe-sepa}, we obtain $E_k=\Phi_E(X_k)$.

\begin{theorem}\label{thm:countable-fixed}
Let $\Omega=\{\omega_k\}_{k\in\N}$ be coefficient separating.  Let
$$
   \Phi_E(X)=\sum_{k=1}^\infty\omega_k(X)E_k
$$
be an element of $\mathcal A_\Omega(B(H_1),B(H_2))$.  Then
$$ \Phi_E \text{ is } C^*\text{-extreme in }\mathcal A_\Omega$$
if and only if
$$
   E_k \text{ are mutually orthogonal projections and }
   \sum_{k=1}^\infty E_k=I\text{ in }\SOT.
$$
\end{theorem}

\begin{proof}
As in the finite-dimensional case, the correspondence
$$
   E=\{E_k\}_{k\in\N}
   \longmapsto
   \Phi_E
$$
is injective.  It also preserves $C^*$-convex combinations:
$$
   \sum_{r=1}^m C_r^*\Phi_{E^{(r)}}(X)C_r
   =
   \sum_{k=1}^\infty \omega_k(X)
   \left(\sum_{r=1}^m C_r^*E_k^{(r)}C_r\right),
$$
with the convergence in SOT.

Therefore $\Phi_E$ is $C^*$-extreme in $\mathcal A_\Omega$ if and only if the associated POVM $E$ is $C^*$-extreme among normalized POVMs on the countable space $\N$.
The $C^*$-extreme normalized POVMs on countable spaces are precisely spectral measures, see \cite[Theorem 3.11]{BBK21}.  Hence $E=\{E_k\}_{k\in\N}$ is $C^*$-extreme if and only if $E_k$ are mutually orthogonal projections with $\sum_kE_k=I$ in SOT.  This proves the theorem.
\end{proof}

\begin{proposition}\label{prop:sot-orthogonal}
Let $\{P_k\}_{k=1}^\infty$ be projections on $H_2$ such that
$$\sum_{k=1}^\infty P_k=I$$
in the strong operator topology.  Then
$$ P_jP_k=0,
   \qquad j\ne k.$$
\end{proposition}

\begin{proof}
Fix $k$ and take $x\in P_kH_2$.  Since $P_kx=x$,
$$(I-P_k)x=0.$$
Because
$$I-P_k=\sum_{j\ne k}P_j$$
in SOT, we get
$$0=\langle (I-P_k)x,x\rangle
    =\sum_{j\ne k}\langle P_jx,x\rangle.$$
The series consists of nonnegative terms.  Therefore each term $\langle P_jx,x\rangle=0,$ for $j\neq k$.
Since $P_j\ge 0$, this implies $P_jx=0$.  Thus $P_jP_k=0$ for $j\ne k$.
\end{proof}

The previous theorem is completely rigorous for the fixed-preparation class $\mathcal A_\Omega$.  To recover the original full USEB statement, one needs an additional uniqueness principle for the Holevo representation.

\begin{definition}\label{def:rigidity}\rm
A representation of a USEB map
$$
   \Phi(X)=\sum_{k=1}^\infty \omega_k(X)S_k
$$
is called \emph{unitarily coefficient-rigid} if whenever
$$
   \Psi(X)=U^*\Phi(X)U
$$
for a unitary $U\in B(H_2)$ and
$$
   \Psi(X)=\sum_{k=1}^\infty \omega_k(X)R_k
$$
is another representation using the same coefficient states $\omega_k$, then
$$
   R_k=U^*S_kU,
   \qquad k\in\N.
$$
\end{definition}

\begin{theorem}\label{thm:conditional-full}
Let
$$
   \Phi(X)=\sum_{k=1}^\infty \omega_k(X)S_k
$$
be a normal USEB map, where $S_k\ge 0$ and $\sum_kS_k=I$ in SOT.  Assume that the representation is unitarily coefficient-rigid in the sense of Definition \ref{def:rigidity}.  If $\Phi$ is $C^*$-extreme in the set of USEB maps, then every $S_k$ is a projection.  Consequently, the $S_k$ are mutually orthogonal projections.
\end{theorem}

\begin{proof}
Assume that $S_{k_0}$ is not a projection.  Choose $0<a,b<1$, $a\ne b$, and set
$$
   d_k^+=\begin{cases}a,& k=k_0,\\ b,& k\ne k_0,\end{cases}
   \qquad
   d_k^-=1-d_k^+.
$$
Define completely positive maps
$$
   \Psi_\pm(X)=\sum_{k=1}^\infty d_k^\pm\omega_k(X)S_k.
$$
Then $\Psi_++\Psi_-=\Phi$.  Let
$$
   T_+=\Psi_+(I)=bI+(a-b)S_{k_0},
$$
and similarly
$$
   T_-=(1-b)I+(b-a)S_{k_0}.
$$
Both are bounded below by positive multiples of the identity, hence invertible.  Put
$$
   C_\pm=T_\pm^{1/2},
   \qquad
   \Phi_\pm(X)=T_\pm^{-1/2}\Psi_\pm(X)T_\pm^{-1/2}.
$$
Then
$$
   \Phi=C_+^*\Phi_+C_+ + C_-^*\Phi_-C_-,
   \qquad C_+^*C_+ + C_-^*C_-=I.
$$
Moreover $\Phi_\pm$ are again a USEB maps with POVM are
$$
   R_k^\pm=d_k^\pm T_\pm^{-1/2}S_kT_\pm^{-1/2}\ge 0,
   \qquad \sum_k R_k^\pm=I
$$
in SOT.
By $C^*$-extremality, $\Phi_+$ is unitarily equivalent to $\Phi$.  By coefficient rigidity,
\begin{equation}\label{Rk}
    R_{k_0}^+=U^*S_{k_0}U
\end{equation}
for some unitary $U$.  Hence $R_{k_0}^+$ and $S_{k_0}$ must have the same spectrum.

Since $T_+$ commutes with $S_{k_0}$,
$$
   R_{k_0}^+
   =aS_{k_0}\bigl(bI+(a-b)S_{k_0}\bigr)^{-1}.
$$
Thus the spectrum $t\in\sigma(S_{k_0})$ is transformed by
$$
   f(t)=\frac{at}{b+(a-b)t}.
$$
For $a\neq b$, the equation $f(t)=t$ has solutions $t=0$ or $t=1$. Hence if $S_{k_0}$ is not a projection, then $\sigma(S_{k_0})\cap(0,1)\ne\emptyset$. This gives
$$
   \sigma(R_{k_0}^+)\ne \sigma(S_{k_0}),
$$
a contradiction with \eqref{Rk}.  Therefore $S_{k_0}$ is a projection.  Since $k_0$ was arbitrary, all $S_k$ are projections.  Mutual orthogonality follows from Proposition \ref{prop:sot-orthogonal}.
\end{proof}

\section{Projection-valued representations of maximal dilation USEB maps}
In finite-dimensional settings, it is shown in \cite{BaHo24} that $C^*$-extremality is equivalent to the maximal dilation of USEB maps. In this section, we characterize maximal dilation USEB maps in infinite dimensions without assuming either coefficient-separating or unitary coefficient rigidity.  We show that maximality provides a
projection-valued representation of USEB maps. The argument is based on a dilation
through a countable commutative von Neumann algebra.

Let
$H_1$ and $H_2$ be separable Hilbert spaces, and let
$\Phi:B(H_1)\to B(H_2)$ be a normal USEB map.

\begin{definition}
A normal USEB map
$\Gamma:B(H_1)\to B(K)$
is called a \emph{normal USEB dilation} of $\Phi$ if there exists an
isometry $V:H_2\to K$ such that
\begin{equation}\label{eq1}
    \Phi(X)=V^*\Gamma(X)V,
\end{equation}
for every $X\in B(H_1)$.
The dilation is called \emph{trivial} if
\begin{equation}\label{eq2}
    \Gamma(X)V=V\Phi(X),
\end{equation}
for every $X\in B(H_1)$.
The map $\Phi$ is called \emph{maximal} if every normal  USEB dilation of $\Phi$ is trivial.
\end{definition}

With the decomposition $K = VH_2 \oplus (VH_2)^\perp,$
we may write
\begin{equation*}
    \Gamma(X)
=
\begin{pmatrix}
\Phi(X) & B_X\\
C_X & D_X
\end{pmatrix}.
\end{equation*}

The compression condition \eqref{eq1}
determines only the upper-left block, while
$B_X, C_X$ and $D_X$ can be arbitrary.
In contrast, the maximal condition \eqref{eq2}
forces $B_X=C_X=0$. Therefore, the dilation introduces no new structure interacting with $\Phi$.

The following is projection-valued representations of Maximal USEB maps.

\begin{theorem}
A normal USEB map
$
\Phi:B(H_1)\to B(H_2)
$
is maximal dilation if and only if there exists a finite
or countable family of linear extremal normal states
$\{\varphi_j\}_{j\in J}$ on $B(H_1)$ and a family of mutually
orthogonal projections
$\{P_j\}_{j\in J}$ on $H_2$ such that
$
\sum_{j\in J}P_j=I_{H_2}
$
in the SOT and
\begin{equation}\label{pro-rep}
    \Phi(X)=\sum_{j\in J}\varphi_j(X)P_j
\end{equation}
for every $X\in B(H_1)$.
\end{theorem}

\begin{proof}

\textbf{$(\Rightarrow)$} Suppose that $\Phi$ is a maximal dilation normal USEB maps. Since $\Phi$ is strongly entanglement breaking, it
admits a Holevo representation
\begin{equation}
    \Phi(X)=\sum_{k=1}^{\infty}\omega_k(X)S_k,
\end{equation}
where every $\omega_k$ is a normal state on $B(H_1)$,
$S_k\geq 0$, and
$
\sum_{k=1}^{\infty}S_k=I_{H_2}
$
in the SOT.

We first follow the steps in \cite[Proposition 2.5]{MS25} to show that a USEB map is dilated by a map with commutative range.
Define
$\Omega:B(H_1)\to\ell^\infty(\mathbb N)$
by
$\Omega(X)=(\omega_1(X),\omega_2(X),\ldots).$
The map $\Omega$ is unital and positive. Since its range is a commutative $C^*$-algebra, positivity implies complete positivity.
Moreover, $\Omega$ is normal because each coordinate functional
$\omega_k$ is normal.

We then define
$\eta:\ell^\infty(\mathbb N)\to B(H_2)$
by
$\eta((a_k)_{k\geq 1})
=
\sum_{k=1}^{\infty}a_kS_k$. For a general bounded sequence $(a_k)$, the series is understood in the
weak operator topology. 

The map $\eta$ is unital because
$\eta(1,1,\ldots)=\sum_{k=1}^{\infty}S_k=I_{H_2}$. It is positive, and hence completely positive, because its domain is
commutative. It is also normal since if
$0\leq a^{(\alpha)}\uparrow a$
in $\ell^\infty(\mathbb N)$, then for every $\xi\in H_2$,
\begin{align*}
\left\langle
\eta(a^{(\alpha)})\xi,\xi
\right\rangle
=
\sum_{k=1}^{\infty}
a_k^{(\alpha)}
\left\langle S_k\xi,\xi\right\rangle 
\longrightarrow
\sum_{k=1}^{\infty}
a_k
\left\langle S_k\xi,\xi\right\rangle 
=
\left\langle\eta(a)\xi,\xi\right\rangle
\end{align*}
by monotone convergence. By construction $\Phi=\eta\circ\Omega.$ Let $ \eta(a)=V^*\pi(a)V,
 a\in\ell^\infty(\mathbb N)$,
be a normal Stinespring representation of $\eta$, where
$V:H_2\to K$ is an isometry and
$
\pi:\ell^\infty(\mathbb N)\to B(K)
$
is a normal unital $*$-representation.

Define $\Gamma=\pi\circ\Omega: B(H_1)\to B(K)$. Then $\Phi(X)=V^*\Gamma(X)V$ is a dilation of $\Phi$. Let $e_k\in\ell^\infty(\mathbb N)$ denote the $k$th coordinate
projection and set
$Q_k=\pi(e_k)$. Since $\pi$ is a normal $*$-representation, the operators $Q_k$ are
mutually orthogonal projections and
$
\sum_{k=1}^{\infty}Q_k=I_K
$
in the SOT.

Furthermore,
\begin{equation*}
    \Gamma(X)=\pi\big(\Omega(X)\big)=\pi\big((\omega_k(X))_{k\geq 1}\big)=\sum_{k=1}^{\infty}\omega_k(X)Q_k.
\end{equation*}

Consequently, $\Gamma$ is a normal USEB map and its range
is contained in the commutative von Neumann algebra
$
\pi(\ell^\infty(\mathbb N)).
$

Since $\Phi$ is maximal and $\Gamma$ is a normal USEB
dilation of $\Phi$, the dilation must be trivial. Therefore,
$\Gamma(X)V=V\Phi(X)$ for every $X\in B(H_1)$. It follows that
$\Gamma(X)(VH_2)\subseteq VH_2$
for every $X\in B(H_1)$. Since
$\Gamma(X^*)=\Gamma(X)^*$,
the subspace $VH_2$ is also invariant under $\Gamma(X)^*$.
Therefore, $VH_2$ is a reducing subspace for every operator
$\Gamma(X)$.
Let
$P=VV^*$
be the orthogonal projection of $K$ onto $VH_2$, then
$P\Gamma(X)=\Gamma(X)P$ for every $X\in B(H_1)$.

Let
$
\mathcal M=W^*(\Gamma(B(H_1)))
$
be the commutative von Neumann algebra generated by the range of $\Gamma$.
Since $P$ commutes
with every $\Gamma(X)$, it commutes with the whole von Neumann algebra $\mathcal{M}$.

Since $\mathcal{M}\subset\pi(\ell^\infty(\mathbb N))$ there exists a finite or countable family of mutually orthogonal
nonzero projections
$
\{R_j\}_{j\in J}\subseteq\mathcal M
$
such that
$
\sum_{j\in J}R_j=I_K
$
in the SOT and
$
R_j\mathcal M=\mathbb C R_j
$
for every $j\in J$.
Thus for every $X\in B(H_1)$ and every
$j\in J$ there exists a scalar denoted by $\varphi_j(X)$ such that
$\Gamma(X)R_j=\varphi_j(X)R_j$.
Equivalently,
$$\Gamma(X)=\sum_{j\in J}\varphi_j(X)R_j$$
in the SOT. Fix a unit vector
$\xi_j\in R_jK$. Then
$\varphi_j(X)=\left\langle\Gamma(X)\xi_j,\xi_j\right\rangle$. Thus $\varphi_j$ is a normal positive linear functional because $\Gamma$ is positive and normal. Morover, since $\Gamma$ is unital,
$\varphi_j(I)=\left\langle\Gamma(I)\xi_j,\xi_j\right\rangle
=\|\xi_j\|^2=1$. Therefore, each $\varphi_j$ is a normal state on $B(H_1)$.

For each $j\in J$, let $P_j=V^*R_jV\in B(H_2)$. We prove that every $P_j$ is a projection. Since $P=VV^*$ commutes with every element of $\mathcal M$, it commutes
with every $R_j$. Therefore,
\begin{equation*}
    P_j^2=V^*R_jVV^*R_jV =V^*R_jPR_jV=V^*PR_j^2V =V^*PR_jV.
\end{equation*}

Since $PV=V$ and $V^*P=V^*$, we obtain $P_j^2=V^*R_jV=P_j$.
Thus $P_j$ is a projection.

For $j\neq l$, since $R_jR_l=0$ and $PR_j=R_jP$, we have
\begin{align*}
P_jP_l=V^*R_jVV^*R_lV=V^*R_jPR_lV=V^*PR_jR_lV=0.
\end{align*}

Hence the projections $P_j$ are mutually orthogonal. Finally,
\begin{align*}
\sum_{j\in J}P_j=\sum_{j\in J}V^*R_jV=
V^*\left(\sum_{j\in J}R_j\right)V=V^*I_KV=I_{H_2},
\end{align*}
where the sum converges in the SOT.

Therefore
\begin{align*}
\Phi(X)
&=
V^*\Gamma(X)V=
V^*
\left(
\sum_{j\in J}\varphi_j(X)R_j
\right)
V \\
&=
\sum_{j\in J}
\varphi_j(X)V^*R_jV =
\sum_{j\in J}\varphi_j(X)P_j.
\end{align*}

Thus $\Phi$ has a projection-valued representation 
where the $\varphi_j$ are normal states and the $P_j$ are mutually
orthogonal projections summing to the identity in the strong operator topology. Each state $\varphi_i$ is linear extremal is proved similarly as in \cite[Lemma 4.3]{BaHo24}.

$(\Leftarrow)$ Suppose that a normal USEB map $\Phi$ has the projection-valued representaion \eqref{pro-rep}. Let
$\Gamma:B(H_1)\longrightarrow B(K)$
be an arbitrary normal USEB dilation of $\Phi$. Thus, there exists an
isometry
$V:H_2\longrightarrow K$
such that
$$\Phi(X)=V^*\Gamma(X)V,
\quad X\in B(H_1).$$
We show that this dilation is trivial, that is,
$\Gamma(X)V=V\Phi(X)$ for all $X\in B(H_1)$. Since $\Gamma$ is a normal USEB map, it has a finite or countable
Holevo representation
\begin{equation}\label{gamma}
    \Gamma(X)=\sum_{k\in I}\omega_k(X)E_k,
\qquad X\in B(H_1),
\end{equation}
where each $\omega_k$ is a normal state on $B(H_1)$,
$E_k\in B(K)_+,$
and
$\sum_{k\in I}E_k=I_K$
in the SOT. For a general
$X\in B(H_1)$, the series defining $\Gamma(X)$ in \eqref{gamma} is understood in the
weak operator topology.

Fix $j\in J$ and let
$0\neq \xi\in P_jH_2.$
Since $P_j\xi=\xi$ and the projections $P_i$ are mutually orthogonal,
we have
$\Phi(X)\xi=\varphi_j(X)\xi,
\quad X\in B(H_1)$.
Consequently,
$$\varphi_j(X)\|\xi\|^2=
\langle \Phi(X)\xi,\xi\rangle=
\langle \Gamma(X)V\xi,V\xi\rangle=
\sum_{k\in I}
\omega_k(X)
\langle E_kV\xi,V\xi\rangle.$$

For each $k\in I$, let
$$\alpha_k(\xi)
=
\frac{\langle E_kV\xi,V\xi\rangle}{\|\xi\|^2}.$$
Then
$\alpha_k(\xi)\geq 0$
and, since $\sum_kE_k=I_K$ in the SOT,
$$\sum_{k\in I}\alpha_k(\xi)
=
\frac{1}{\|\xi\|^2}
\left\langle
\left(\sum_{k\in I}E_k\right)V\xi,V\xi
\right\rangle
=1.$$
Therefore,
$\varphi_j
=
\sum_{k\in I}\alpha_k(\xi)\omega_k$
as normal states on $B(H_1)$.

Since each $\varphi_j$ is linearly extremal, if $\alpha_k(\xi)>0$ then $\omega_k=\varphi_j$. Set
$$I_j=\{k\in I:\omega_k=\varphi_j\}.$$
If $k\notin I_j$, then the preceding claim implies
$\alpha_k(\xi)=0.$
Hence
$\langle E_kV\xi,V\xi\rangle=0.$
Since $E_k\geq 0$, we obtain
$E_k^{1/2}V\xi=0,$
and therefore
$E_kV\xi=0$ for all $k\notin I_j$.

We next prove that
$\Gamma(X)V\xi=\varphi_j(X)V\xi.$
Let $\eta\in K$. Using the weak operator convergence of the Holevo
series, we have
$$\langle \Gamma(X)V\xi,\eta\rangle
=
\sum_{k\in I}
\omega_k(X)\langle E_kV\xi,\eta\rangle=
\sum_{k\in I_j}
\varphi_j(X)\langle E_kV\xi,\eta\rangle,$$
because $E_kV\xi=0$ whenever $k\notin I_j$. Thus
$$
\langle \Gamma(X)V\xi,\eta\rangle
=
\varphi_j(X)
\left\langle
\left(\sum_{k\in I_j}E_k\right)V\xi,\eta
\right\rangle.
$$
Moreover,
$$\left(\sum_{k\in I_j}E_k\right)V\xi=
\left(\sum_{k\in I}E_k\right)V\xi
-
\left(\sum_{k\notin I_j}E_k\right)V\xi=
V\xi,$$
where the sums converge in the SOT and every term
$E_kV\xi=0$ with $k\notin I_j$. Consequently,
$\langle \Gamma(X)V\xi,\eta\rangle
=
\varphi_j(X)\langle V\xi,\eta\rangle$
for every $\eta\in K$. Hence
$\Gamma(X)V\xi
=
\varphi_j(X)V\xi.$
Since
$\Phi(X)\xi=\varphi_j(X)\xi,$
we conclude that
$\Gamma(X)V\xi
=
V\Phi(X)\xi$
for every $\xi\in P_jH_2$ and every $j\in J$.

It remains to extend this identity to all of $H_2$. Let
$\zeta\in H_2$. Since
$\sum_{j\in J}P_j=I_{H_2}$, we have
$\zeta=\sum_{j\in J}P_j\zeta$
with convergence in norm. For every finite subset $F\subseteq J$,
$$\Gamma(X)V\left(\sum_{j\in F}P_j\zeta\right)
=\sum_{j\in F}\Gamma(X)VP_j\zeta=
\sum_{j\in F}V\Phi(X)P_j\zeta =
V\Phi(X)\left(\sum_{j\in F}P_j\zeta\right).$$
Passing to the norm limit and using the boundedness of
$\Gamma(X)V$ and $V\Phi(X)$ gives
$$\Gamma(X)V\zeta=V\Phi(X)\zeta.$$
Therefore,
$\Gamma(X)V=V\Phi(X)$ for all $X\in B(H_1)$.
Thus every normal USEB dilation of $\Phi$ is trivial, and hence
$\Phi$ is maximal.
\end{proof}

\begin{remark}
We do not claim that the original effects $S_k$ in an arbitrary
Holevo representation \eqref{USEB} of $\Phi$ must be projections. Instead, we
constructs a new representation whose output effects are projections.
This distinction is essential because Holevo representations need not be
unique.
\end{remark}

For infinite-dimensional systems, we can follow the line in \cite[Theorem 1.13, $i)\Rightarrow ii$)]{BaHo24} to show that all maximal dilation normal USEB maps are $C^*$-extreme points.
We include the detailed proof of this implication for completeness.

\begin{theorem}[\cite{BaHo24}, Theorem 1.13]
Let $H_1,H_2$ be separable Hilbert spaces, and let
$\Phi:B(H_1)\to B(H_2)$ be a maximal normal USEB map.
Then $\Phi$ is a $C^*$-extreme point of the class of normal USEB maps.
\end{theorem}

\begin{proof}
Consider an arbitrary proper $C^*$-convex decomposition
\begin{equation}\label{eq:decomp}
  \Phi(X)=\sum_{j=1}^m A_j^*\Phi_j(X)A_j,
  \qquad X\in B(H_1),
\end{equation}
where each $A_j\in B(H_2)$ is invertible, each
$\Phi_j: B(H_1)\to B(H_2)$ is a normal USEB map, and
\begin{equation}\label{eq:normalization}
  \sum_{j=1}^m A_j^*A_j=I_{H_2}.
\end{equation}

Set $K=H_2^{\oplus m}$ and define
\[
  \Gamma(X)=\Phi_1(X)\oplus\cdots\oplus\Phi_m(X),
  \qquad X\in B(H_1).
\]
The direct sum $\Gamma$ is again a normal USEB map. Indeed, each
$\Phi_j$ admits a finite or countable normal Holevo representation,
and their finite direct sum has a normal Holevo representation obtained
by placing the corresponding positive coefficients on the $j$th
diagonal block. The resulting coefficients sum strongly to $I_K$.

Define $V:H_2\to K$ by
\[
  V\xi=(A_1\xi,\ldots,A_m\xi),\qquad \xi\in H_2.
\]
By \eqref{eq:normalization},
\[
  \|V\xi\|^2
  =\sum_{j=1}^m\|A_j\xi\|^2
  =\langle\xi,\xi\rangle,
\]
so $V$ is an isometry. Moreover, \eqref{eq:decomp} gives
\[
  V^*\Gamma(X)V=\Phi(X),\qquad X\in B(H_1).
\]
Thus $(\Gamma,K,V)$ is a normal USEB dilation of $\Phi$.
Since $\Phi$ is maximal, this dilation is trivial:
\[
  \Gamma(X)V=V\Phi(X),\qquad X\in B(H_1).
\]
Comparing the $j$th components yields
\begin{equation}\label{eq:intertwine}
  \Phi_j(X)A_j=A_j\Phi(X)
  \qquad (X\in B(H_1),\ 1\le j\le m).
\end{equation}
Because unital completely positive maps are $*$-preserving, applying
\eqref{eq:intertwine} to $X^*$ and taking adjoints gives
\begin{equation}\label{eq:adjoint-intertwine}
  A_j^*\Phi_j(X)=\Phi(X)A_j^*
  \qquad (X\in B(H_1)).
\end{equation}
Combining \eqref{eq:intertwine} and
\eqref{eq:adjoint-intertwine}, we obtain
\[
  A_j^*A_j\Phi(X)
  =A_j^*\Phi_j(X)A_j
  =\Phi(X)A_j^*A_j.
\]
Hence
\begin{equation}\label{eq:commutation}
  A_j^*A_j\in\Phi( B(H_1))'
  \qquad (1\le j\le m).
\end{equation}

Take the polar decomposition $A_j=U_j|A_j|$, where
$|A_j|=(A_j^*A_j)^{1/2}$. Since $A_j$ is invertible, $U_j$ is
unitary and $|A_j|$ is positive and invertible. By
\eqref{eq:commutation} and continuous functional calculus,
$|A_j|$ and $|A_j|^{-1}$ commute with $\Phi(X)$ for every $X$.
Substituting the polar decomposition into \eqref{eq:intertwine},
\[
  \Phi_j(X)U_j|A_j|=U_j|A_j|\Phi(X).
\]
Multiplying on the left by $U_j^*$ and on the right by
$|A_j|^{-1}$ gives
\[
  U_j^*\Phi_j(X)U_j
  =|A_j|\Phi(X)|A_j|^{-1}
  =\Phi(X).
\]
Therefore
\[
  \Phi_j(X)=U_j\Phi(X)U_j^*
  \qquad\text{for every }X\in B(H_1).
\]
Thus every summand in the arbitrary proper $C^*$-convex decomposition
\eqref{eq:decomp} is unitarily equivalent to $\Phi$. Consequently,
$\Phi$ is $C^*$-extreme in the class of normal USEB maps.
\end{proof}

\textbf{AI assistance.} AI tools were used in literature search, mathematical derivations, proof organization and language editing.

\end{document}